\documentclass[11pt]{article}

\usepackage{geometry}
\usepackage{amsmath,amssymb,amsthm,mathtools}
\usepackage{xcolor}
\usepackage{booktabs,graphicx,tabularx}
\usepackage{setspace}
\usepackage{microtype}
\usepackage[round,authoryear]{natbib}
\usepackage{url}

\usepackage[colorlinks=true,linkcolor=blue!45!black,citecolor=blue!45!black,urlcolor=blue!45!black]{hyperref}
\providecommand{\doi}[1]{\href{https://doi.org/#1}{\nolinkurl{https://doi.org/#1}}}
\newtheorem{proposition}{Proposition}

\newcommand{\Prb}{\mathop{\mathrm{Pr}}}
\newcommand{\argmax}{\mathop{\mathrm{arg\,max}}}

\usepackage{authblk}
\usepackage{orcidlink}

\title{When Should Unused Audit Capacity Expire? A Two-Period Inspection Game}

\author{Philipp Külpmann\,\orcidlink{0000-0003-3757-7172}}

\affil{Institute of Economics, Corvinus University of Budapest, Budapest, Hungary\\
Vienna Center for Experimental Economics, University of Vienna, Vienna, Austria\\
\texttt{philipp.kulpmann@uni-corvinus.hu}}

\date{\today}

\hypersetup{
 pdftitle={When Should Unused Audit Capacity Expire? A Two-Period Inspection Game},
 pdfauthor={Philipp Külpmann},
 pdfkeywords={auditing without commitment; inspection capacity; expiring authorization; dynamic enforcement; verification}
}

\begin{document}
\maketitle
%{\small
%\noindent\makebox[\linewidth][c]{\textbf{Highlight}}\par
%\vspace{0.1em}
%\noindent When audit costs are sufficiently low and the auditor cannot commit, a unique intermediate durability level outperforms both certain expiration and perfect durability.\par
%}

\begin{abstract}
Should an auditor be allowed to carry unused audit capacity forward or can they benefit if there is a chance it expires?
An audit authorization that remains available tomorrow supports later enforcement, but its continuation value can discourage an auditor from using it today.
A two-period game with independent claimants, one consumable audit authorization, perfect verification, finite sanctions, and no ability to commit to auditing isolates this trade-off.
In the mixed equilibrium, claimant indifference fixes the audit probability conditional on a high claim.
Greater durability raises the opportunity cost of using the audit slot today.
False filing then increases until the probability of fraud after a high claim is high enough to make the auditor willing to use the slot.
When audit costs are sufficiently low relative to losses from undetected fraud and the prevalence of legitimate claimants, a unique intermediate survival rate yields greater expected auditor payoff than either certain expiration or perfect
durability, even though durability has no direct resource cost.
Under full policy commitment with costless public disposal, value is weakly increasing in durability.
\end{abstract}

\clearpage
\section{Introduction}
Suppose a grant programme reserves one specialist review slot for the final reimbursement claims of two different recipients.\footnote{The slot represents staff time to check a claim before payment.
For example, the Managing Authority for England's European Social Fund may
request supporting documents before paying a reimbursement claim
(\href{https://www.gov.uk/government/publications/esf-claim-applications-and-self-declared-adjustments/claims-process-for-grant-recipients}
{\emph{Claims Process for Grant Recipients}}, sections~3 and~11).
In the example, that staff time can be reassigned because it comes from a
shared team. The UK Government Internal Audit Agency describes a similar
staffing arrangement, in which auditors are drawn from a pool and deployed
where staff are needed
(\href{https://assets.publishing.service.gov.uk/media/669f7aaece1fd0da7b592aae/GIAA_ARA_2023-24.pdf}
{\emph{Annual Report and Accounts 2023--24}}, p.~26).}
The slot is available for the first claim.
Using it leaves no slot for the second claim.
If the slot is not used for the first claim, the shared review team may reassign it to another programme before the second claim arrives.
The funding authority sets the programme's priority for keeping the slot.
% Each recipient can see whether a review is available before deciding whether to file.
Higher priority makes it more likely that the programme will keep an unused
slot for the second claim. Using the slot on the first claim then means
giving up a better chance to check the second.
Should the funding authority let the programme keep an unused review slot until the next claim, or should it sometimes make the slot available to another programme?

%How long should a grant programme be allowed to hold an unused verification
%slot? The guidance for England's European Social Fund describes how grant
%managers can request evidence before authorising a reimbursement. Separately,
%the UK Government Internal Audit Agency pools auditors and deploys them where
%staffing falls short.\footnote{See the Department for Work and Pensions,
%\href{https://www.gov.uk/government/publications/esf-claim-applications-and-self-declared-adjustments/claims-process-for-grant-recipients}
%{\emph{Claims Process for Grant Recipients}}, version 9.3 (2023), sections 2.2,
%3 and 11, and the Government Internal Audit Agency,
%\href{https://assets.publishing.service.gov.uk/media/669f7aaece1fd0da7b592aae/GIAA_ARA_2023-24.pdf}
%{\emph{Annual Report and Accounts 2023--24}}, p.~26.}
%These practices motivate the stylized closeout problem presented in this paper in which a programme
%processes its last two reimbursement claims from different recipients.
%
%The programme reserves one specialist review slot for the two claims. The slot
%is available for the first claim, and using it leaves no slot for the second.
%If unused, it returns to the shared service at a deadline set by the funding
%authority. Each recipient can see whether the slot is available before deciding
%whether to file.
%
%A later deadline makes it more likely that a slot saved for the second claim
%will still be available when that claim arrives. The local officer has more
%reason to save the slot and may be less willing to check the first claim.

Our model asks whether an intermediate carryover probability set by, for example, the funding authority can yield a higher expected auditor payoff than either certain expiration or perfect durability.
The two claimants have independent private types and one opportunity to file each. Each is either
entitled to a high claim or can file that claim falsely. The local auditor observes the claim
before deciding whether to use the authorization and cannot commit to a future
audit decision. The designer sets the survival probability of the unused slot
at no direct resource cost.

When audit costs are sufficiently low
relative to the loss from an undetected false claim and the prevalence of legitimate
claimants, a unique intermediate durability level maximizes the auditor's expected
payoff. It performs strictly better than both certain expiration and perfect
durability. In the symmetric two-period benchmark, the endpoints have equal value
and are jointly optimal at or above the cutoff: expiration places the one-token game
first and the no-token game second, whereas perfect durability reverses their order.
The equal endpoint values use equal period weights, but the strict interior optimum
persists for an explicit open interval of unequal weights around the symmetric case.

The mechanism operates through posterior adjustment. In the mixed region,
claimant indifference fixes the audit probability after a high claim from the gain
to undetected fraud and the sanction after detection. Greater durability raises
the opportunity cost of auditing today. To keep the auditor willing to mix, more
low types must file falsely, increasing the fraud posterior after a claim.
Conditional audit intensity therefore remains unchanged, but high claims occur more
often and actual period-one audit incidence rises. Partial durability balances the
continuation value of unused capacity against this endogenous deterioration in claim
composition.
Here durability is itself the design variable: it both determines the continuation
cost of current auditing and preserves the future audit opportunity.

For any fixed survival rate, the period-one subgame has the sequential-audit
indifference logic familiar from static no-commitment audit models such as
\citet{Khalil1997} and \citet*{ChatterjeeMortonMukherji2008}. The continuation value
lost when the token is used acts here as an additional effective cost of current
auditing.

Dynamic no-commitment models by \citet{ChenLiu2005,ChenLiu2007} follow an agent
with a persistent private type, so a first-period audit can reveal information that improves
the continuation contract. \citet{ChenLiu2005} permit periodic auditing, whereas \citet{ChenLiu2007}'s tenure-track model does not permit a second-period audit.
In the present setting, using the token instead removes an independent future claimant's audit
opportunity. Recursive inspection games allocate a fixed number of inspections over
time \citep{vonStengel2016}.

\citet{Ichihashi2025} studies policing without commitment under a search
capacity constraint. In his model, limiting what the police learn about
agents' private types can improve deterrence. Here the information structure is
fixed, and the designer chooses how likely an unused audit opportunity is to
carry over. The resulting trade-off runs across claims: a greater chance of
being able to audit the second claim raises the opportunity cost of auditing the
first.

\citet{Taori2026} studies sequential short-lived agents and exhaustible verification
checks, with a principal who commits ex ante to an allocation mechanism. Work on
capacity-constrained verification similarly studies committed allocation
\citep{BrzustowskiErlanson2024,ErlansonKleiner2026}.
\citet*{DasYuZhang2026}
optimize committed adaptive and non-adaptive audit policies, including policies with
a limited audit budget. \citet{SolanZhao2021} instead impose a renewable per-period
monitoring constraint. These environments clarify the difference between a fixed
capacity constraint, a renewable constraint, and a survival rule applied to an
unused authorization.

\citet{AchimKnoepfle2024} study costly inspection under limited commitment in a persistent relational environment; in this paper, the audited parties are independent and the central state variable is an exhaustible authorization that may expire.

\citet*{LiMakhdoumiPekec2025} study repeated post-allocation inspection within a
committed direct mechanism. Their capacity extension imposes a separate expected
inspection-probability bound in each round. Because the model has no intertemporal
audit-stock state, unused inspection capacity is not carried across rounds.

Other models show how limited commitment and enforcement capacity can generate
nonmonotone outcomes through different channels.
\citet*{ArozamenaBesfamilleSanguinetti2010} study enforcement design when the
government cannot commit to its audit policy. In the one-stage multi-site
allocation game of \citet*{DeutschGolanyGoldbergRothblum2013}, an inspector's
equilibrium utility can be nonmonotone in available resources;
\citet*{GambatoGanglmairKraemer2025} obtain adverse strategic effects of regulatory
capacity in a different environment. Dynamic verification paths arise without a
consumable token in \citet*{LiLibgober2026}, while
\citet*{KhalilKimLawarree2019} examine how a use-it-or-lose-it, non-rollover budget
rule changes bureaucratic effort incentives. These models use different state
variables and timing from the surviving one-token environment considered here.

Section~\ref{sec:model} presents the model, Section~\ref{sec:equilibrium}
characterizes equilibrium behavior, and Section~\ref{sec:design} solves the
designer's durability problem and develops the full-commitment benchmark.
Finally, Section~\ref{sec:conclusion} discusses the economic and institutional
interpretation and concludes.

\section{Model}\label{sec:model}

\subsection{Players, timing, and capacity}

There is a designer, an operating auditor, and two short-lived claimants indexed by
$t\in\{1,2\}$. The designer and auditor share the same payoff objective, called the
auditor payoff throughout. Before
play, the designer selects a survival probability $s\in[0,1]$. This choice has no
direct cost. The auditor begins period 1 with one indivisible audit token.

In each period, claimant $t$ privately observes a type
$\theta_t\in\{H,L\}$, independently drawn with
$\Prb(\theta_t=H)=\pi\in(0,1)$. An $H$ type is entitled to a high claim and files
it. That filing is treated as automatic; equivalently, it is strictly optimal under
a positive entitlement payoff that is unaffected by auditing. An $L$ type chooses
between honest non-filing and a false high claim. Upon a high claim, if a token is
available, the auditor observes the claim and chooses an audit probability. An
audit is perfect, costs $c>0$, and consumes the token. If the period-1 token is not
used, it survives with probability $s$. Token availability is
publicly observed before claimant 2 reports. If no token is available, there is no
alternative verification technology.
The auditor has no public-disposal action before claimant 2
reports; after survival, the next audit decision occurs only after a high claim.

The survival realization is conditionally independent of types, claims, and audit
histories once the period-1 token remains unused.

This structure isolates the durability channel from other dynamic forces.
Independence makes a current audit uninformative about claimant 2, short-lived
claimants remove reputational and relational incentives, a single consumable token
makes the intertemporal opportunity cost transparent, and perfect verification
removes signal noise. Because durability has no direct resource cost, any interior
optimum reflects strategic behavior rather than being driven by a technological cost of token durability.

\subsection{Payoffs, beliefs, and solution concept}

A low type obtains $g>0$ from a false claim that is not audited, pays $F>0$ if the
false claim is audited, and obtains zero from honest non-filing. Hence, if $q$ is
the audit probability conditional on a high claim, the low type's expected payoff
from filing is
\[
 (1-q)g-qF.
\]
The auditor loses $L>0$ from an unaudited false claim and pays $c$ for every audit,
whether the claim is legitimate or false. Legitimate transfers and collected
penalties are normalized out of the auditor's objective. Periods receive equal
weight. We assume that the normalized direct audit costs $\kappa=\frac{c}{L}$ with $0<\kappa<1-\pi$, which ensures that an audit token has positive terminal value.

At every feasible public history at which a token is available, a high claim has positive conditional probability because an $H$ type always files.
Bayes' rule therefore pins the posterior at every reached high-claim information set. The solution concept is perfect Bayesian equilibrium with sequentially optimal auditing. The
characterization concerns equilibrium actions and Bayes posteriors at reached
information sets.
Assessments at structurally impossible histories, including terminal token availability when $s=0$, remain unrestricted; at this boundary, the token-available terminal game described below is merely an auxiliary continuation and is payoff irrelevant.
The durability cutoff point is stated separately.

\section{Equilibrium}\label{sec:equilibrium}
We solve period 2 first, conditional on the public token-availability state.
Without a token, every low type files falsely, so the auditor payoff $V$ from period 2 is
\[
 V^{\mathrm{no}}=-L(1-\pi).
\]
With a token, let $x_2$ be the low type's false-filing probability in period 2. A
high claim then occurs with probability $D_2=\pi+(1-\pi)x_2$, and the posterior
probability of a low type is $(1-\pi)x_2/D_2$. The auditor mixes only when this posterior equals
$c/L=\kappa$; the low type mixes only when
\[
 q^*=\frac{g}{g+F}.
\]
Using Bayes' rule gives
\[
 x_2=\frac{\pi\kappa}{(1-\pi)(1-\kappa)},
 \qquad
 D_2=\frac{\pi}{1-\kappa},
 \qquad
 V^{\mathrm{tok}}=-cD_2=-\frac{L\pi\kappa}{1-\kappa}.
\]
The continuation value of an available token is therefore
\begin{equation}\label{eq:Delta}
 \Delta=V^{\mathrm{tok}}-V^{\mathrm{no}}
 =L\frac{1-\pi-\kappa}{1-\kappa}>0.
\end{equation}

For period 1, let $x_1$ be the low type's false-filing probability,
$D_1=\pi+(1-\pi)x_1$ the high-claim probability, and
\[
 \mu_1(x_1)=\frac{(1-\pi)x_1}{\pi+(1-\pi)x_1}
\]
the posterior probability of a false claimant. Auditing yields current cost $c$
and continuation $V^{\mathrm{no}}$. Not auditing exposes the auditor to current expected loss
$L\mu_1(x_1)$ and preserves expected continuation value $s\Delta$. Thus the net gain
from auditing is
\begin{equation}\label{eq:auditgain}
 L\mu_1(x_1)-c-s\Delta=L\{\mu_1(x_1)-a(s)\},
 \qquad
 a(s)=\kappa+\frac{s \Delta}{L}.
\end{equation}

Here, $a(s)$ is the audit cutoff: it equals the direct audit cost plus the expected opportunity cost of consuming the token, both normalized by the loss from an unaudited false claim, so auditing is optimal precisely when $\mu_1(x_1)\geq a(s)$.

The first proposition solves the game by backward induction and characterizes
equilibrium behavior in the terminal subgame and in every period-1 durability
region.

\begin{proposition}[Equilibrium action and posterior characterization]\label{prop:pbe}
Suppose $\pi\in(0,1)$, $g,F,L>0$, and $\kappa=c/L\in(0,1-\pi)$. Let $q^*=g/(g+F)$ and define the continuation value of a token $\Delta$ and the audit cutoff
$a(s)$ by \eqref{eq:Delta}--\eqref{eq:auditgain}.

\begin{enumerate}
 \item The terminal game conditional on token availability has the unique
 equilibrium-action outcome
 $(x_2,q^*)$, where
 $x_2=\pi\kappa/[(1-\pi)(1-\kappa)]$.
 \item If $0\leq s<1-\kappa$, the period-1 equilibrium-action outcome is unique and in mixed strategies:
 \begin{equation}\label{eq:xs}
  q_1(s)=q^*,
  \qquad
  x_1(s)=\frac{\pi a(s)}{(1-\pi)[1-a(s)]},
  \qquad
  \mu_1(x_1(s))=a(s).
 \end{equation}
 \item If $s=1-\kappa$, the period-1 equilibrium-action set is
 $x_1=1$ and $q_1\in[0,q^*]$.
 \item If $1-\kappa<s\leq1$, the unique period-1 equilibrium-action outcome is
 $x_1=1$ and $q_1=0$.
\end{enumerate}
\end{proposition}

\begin{proof}
Consider first the terminal subgame. If the auditor never audits, every low type
strictly prefers a false claim; the posterior becomes $1-\pi>\kappa$, making no audit
strictly suboptimal. If the auditor surely audits, a low type strictly prefers
honest non-filing; the posterior becomes zero, making sure audit strictly
suboptimal. Hence both sides mix. Indifference of the low type gives $q=q^*$, auditor
indifference makes the posterior equal to $\kappa$, and Bayes' rule gives $x_2$ above. This also yields
$D_2$, $V^{\mathrm{tok}}$, and \eqref{eq:Delta}.

In period 1, comparison of audit and no audit gives \eqref{eq:auditgain}. Suppose
$s<1-\kappa$. Then, using \eqref{eq:Delta},
\[
 a(s)<a(1-\kappa)=1-\pi.
\]
If $q_1<q^*$, a low type strictly files, so $x_1=1$ and
$\mu_1(x_1)=1-\pi>a(s)$; sequential optimality then requires sure audit, contradicting
$q_1<q^*<1$. If $q_1>q^*$, a low type strictly does not file, so $x_1=0$ and
$\mu_1(x_1)=0<a(s)$; sequential optimality requires no audit, contradicting $q_1>q^*>0$.
Thus $q_1=q^*$. Because this probability is strictly between zero and one, the
auditor must be indifferent, so $\mu_1(x_1)=a(s)$. Using Bayes' rule gives
\eqref{eq:xs}. The inequality $a(s)<1-\pi$ ensures $x_1(s)<1$.

At $s=1-\kappa$, the audit threshold is $a(s)=1-\pi$, the largest posterior
attainable because legitimate claimants always file. If $x_1<1$, auditing is strictly
suboptimal; then $q_1=0$ and a low type strictly files, a contradiction. Therefore
$x_1=1$. The auditor is indifferent, and false filing is optimal precisely when
$q_1\leq q^*$, yielding the stated interval. If $s>1-\kappa$, then
$\mu_1(x_1)\leq1-\pi<a(s)$ for every $x_1$, so no audit is uniquely optimal; with $q_1=0$,
every low type strictly files.
\end{proof}

At the cutoff, $x_1=1$ implies posterior $1-\pi=a(1-\kappa)$, so the auditor is
indifferent. In the mixed region, substituting \eqref{eq:xs} into the claim
probability gives the comparative-static calculation \eqref{eq:incidence}
\begin{equation}\label{eq:incidence}
\begin{aligned}
 x_1'(s)&=\frac{\pi\frac{\Delta}{L}}{(1-\pi)[1-a(s)]^2}>0,\\
 D_1(s)&=\frac{\pi}{1-a(s)},
 & \bigl[q^*D_1(s)\bigr]'&=\frac{q^*\pi\frac{\Delta}{L}}{[1-a(s)]^2}>0.
\end{aligned}
\end{equation}
Thus $q^*$ is invariant only conditional on a high claim; unconditional audit
incidence strictly increases with durability inside the mixed region.

\section{The designer's durability problem}\label{sec:design}

The designer's choice of $s$ can now be evaluated using the shared auditor payoff.
Given period-1 cheating probability $x_1$, claim probability $D_1$, and
conditional audit probability $q_1$, expected payoff $W$ over both periods is
\begin{equation}\label{eq:primitiveW}
 W=V^{\mathrm{no}}+s\Delta(1-q_1D_1)-q_1cD_1-(1-q_1)L(1-\pi)x_1.
\end{equation}
The first term is the no-token continuation baseline. The second is the value of a
token that remains unused and survives. The final two terms are current audit cost
and current undetected-fraud loss.

In the mixed region, auditor indifference implies
$D_1(c+s\Delta)=L(1-\pi)x_1$. Substitution into \eqref{eq:primitiveW} cancels the terms
in $q_1$ and gives
\begin{equation}\label{eq:Wmixed}
 W_m(s)=-L(1-\pi)+s\Delta-L(1-\pi)x_1(s),
 \qquad 0\leq s<1-\kappa.
\end{equation}
At the cutoff the same cancellation holds for every supporting
$q_1\in[0,q^*]$, so the auditor payoff is independent of equilibrium selection.
At and above the cutoff, equilibrium payoff is
\begin{equation}\label{eq:Wpure}
 W_p(s)=-2L(1-\pi)+s\Delta,
 \qquad 1-\kappa\leq s\leq1.
\end{equation}
For $s>1-\kappa$, this is the pure no-audit region.

The next proposition uses these equilibrium outcomes to identify the auditor's
globally optimal durability choice.

\begin{proposition}[Optimal durability without audit commitment]\label{thm:design}
Suppose the assumptions of Proposition~\ref{prop:pbe} hold, and let the designer
select $s$ to maximize the auditor payoff without a direct cost of durability.

\begin{enumerate}
 \item If $\kappa<1-\sqrt{\pi}$, then
 \begin{equation}\label{eq:sstar}
  s^*=\frac{1-\sqrt{\pi}-\kappa}{\frac{\Delta}{L}}
    \in(0,1-\kappa)
 \end{equation}
 is the unique global maximizer. 
 \item If $1-\sqrt{\pi}\leq\kappa<1-\pi$, then
 \begin{equation}\label{eq:endpointargmax}
  \argmax_{s\in[0,1]}W(s)=\{0,1\}.
 \end{equation}
\end{enumerate}
\end{proposition}

\begin{proof}
Differentiating \eqref{eq:Wmixed}, using \eqref{eq:xs} and
$a'(s)=\frac{\Delta}{L}$, gives
\begin{align}
 W_m'(s)
  &=\Delta\left[1-\frac{\pi}{[1-a(s)]^2}\right],
  \label{eq:Wprime}\\
 W_m''(s)
  &=-\frac{2L\pi\left(\frac{\Delta}{L}\right)^2}{[1-a(s)]^3}<0.
  \label{eq:Wsecond}
\end{align}
The unique stationary posterior is $a^*=1-\sqrt{\pi}$. It lies above the
initial threshold $a(0)=\kappa$ precisely when
$\kappa<1-\sqrt{\pi}$. Equation \eqref{eq:sstar} then follows from
$a(s^*)=a^*$, and $s^*<1-\kappa$ follows from
$a^*<1-\pi$ for $\pi\in(0,1)$.

For every mixed-region
$s$ when $s^*$ is feasible,
\begin{equation}\label{eq:squareidentity}
 W(s^*)-W_m(s)
 =L\frac{\{[1-a(s)]-\sqrt{\pi}\}^2}{1-a(s)}\geq0,
\end{equation}
with equality only at $s=s^*$.
Setting $s=0$ will yield the strict difference from the endpoints calculated below.
Meanwhile \eqref{eq:Wpure} is strictly increasing, so the
best pure-region payoff is $W(1)$. Direct substitution gives
\begin{align*}
 W(0)
 &=-L(1-\pi)-\frac{L\pi\kappa}{1-\kappa},\\
 W(1)
 &=-2L(1-\pi)+\Delta
  =-L(1-\pi)-\frac{L\pi\kappa}{1-\kappa}.
\end{align*}
Combining these endpoint calculations with
\eqref{eq:squareidentity} evaluated at $s=0$ gives
\begin{equation}\label{eq:strictgain}
 W(s^*)-W(0)
 =\frac{L(1-\sqrt{\pi}-\kappa)^2}{1-\kappa}>0,
 \qquad
 W(0)=W(1).
\end{equation}

Thus $s^*$ strictly dominates the entire mixed region except itself and strictly
dominates the best point of the pure region.

If $\kappa\geq1-\sqrt{\pi}$, then
$a(s)\geq1-\sqrt{\pi}$ for every $s\geq0$. Equation \eqref{eq:Wprime} is
nonpositive at zero and strictly negative for every positive mixed-region $s$, so
$W_m(s)<W(0)$ for $s>0$. Equation \eqref{eq:Wpure} is strictly increasing, so
$W_p(s)<W(1)$ for $s<1$. The endpoint identity then gives exactly the argmax set
in \eqref{eq:endpointargmax}, including the equality case
$\kappa=1-\sqrt{\pi}$.
\end{proof}

When auditing is sufficiently inexpensive, the benefit of preserving unused capacity initially outweighs the additional false filing induced by a higher opportunity cost of current auditing, producing an interior optimum; when auditing is more expensive, this behavioral cost dominates at every intermediate survival rate, leaving complete expiration and perfect durability tied as the optimal endpoints.

Equations \eqref{eq:Wprime}--\eqref{eq:Wsecond} show that within the mixed region
$W_m$ is strictly concave and its unconstrained posterior target is
$a^*=1-\sqrt{\pi}$. The cutoff compares the two marginal effects of increasing
durability from complete expiration. A small increase creates a continuation
benefit by preserving an unused token, but the resulting audit opportunity cost
raises the posterior required for current auditing and induces more false filing.
The first effect dominates at $s=0$ exactly when
$\kappa<1-\sqrt{\pi}$; as $s$ rises, the marginal false-filing loss grows until the
effects balance at $a(s^*)=1-\sqrt{\pi}$. The target and $s^*$ do not depend on $g$
or $F$; those parameters affect the conditional audit probability $q^*$ and audit
incidence, but not the auditor's gross-payoff optimum.

\subsection{An example}

\begin{figure}[htbp]
 \centering
 \caption{Auditor payoff, conditional audit choice, and unconditional audit incidence} 
 \includegraphics[width=\textwidth]{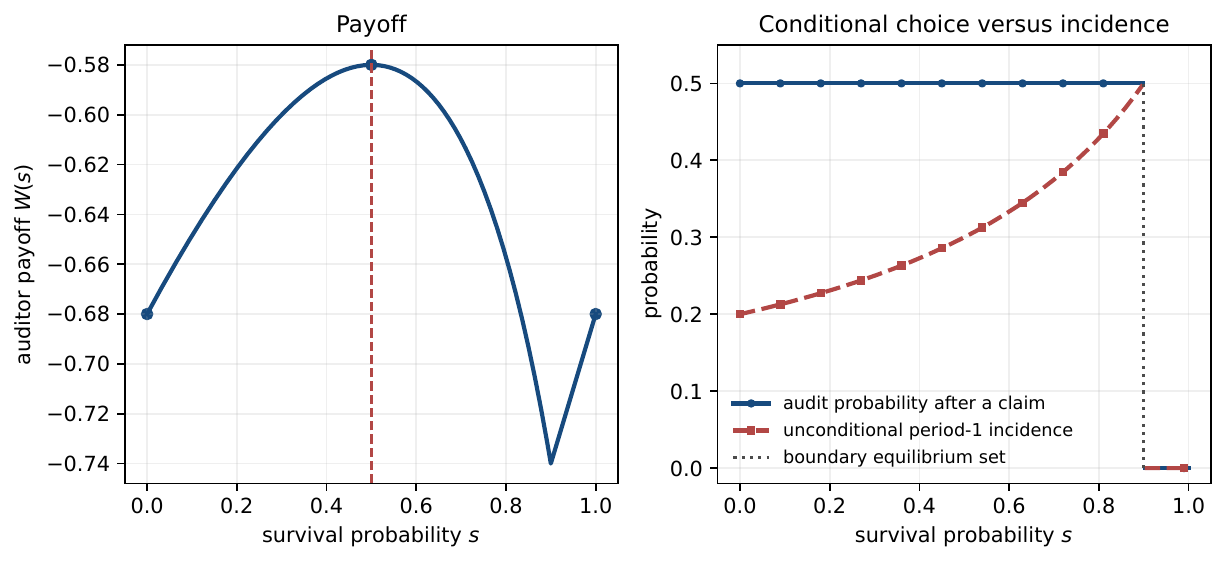}
 \label{fig:numerical}
 \begin{minipage}{0.94\textwidth}\footnotesize
 Notes: The left panel marks $s^*=.5$. The right panel distinguishes the audit
 probability after a claim from the probability that an audit actually occurs in
 period 1. At the dotted mixed/pure boundary $s=1-\kappa=.90$, the vertical
 segment depicts the set-valued audit correspondence.
 \end{minipage}
\end{figure}

The illustration in Figure~\ref{fig:numerical} and Table~\ref{tab:numerical} shows how an intermediate survival rate can maximize the auditor’s payoff and how, for $0\leq s<1-\kappa$, greater survival raises false filing and unconditional audit incidence even though the probability of auditing after a high claim remains fixed. We set the high-type probability to $\pi=0.36$, the normalized audit cost to $\kappa=0.10$, the loss from an unaudited false claim to $L=1$, the gain from successful false filing to $g=1$, and the penalty for an audited false claim to $F=1$.
The left panel of Figure~\ref{fig:numerical} plots the auditor's equilibrium payoff and marks the interior optimum $s^*=0.50$, while the right panel contrasts the audit probability conditional on a high claim with unconditional period-1 audit incidence and marks the equilibrium boundary $s=1-\kappa=0.90$.
Under complete expiration, expected payoff is $-0.68$ and an audit occurs in period 1 with probability $0.20$.
As durability rises through the mixed region, the conditional audit probability remains one half,
but false claims and actual audit incidence increase. Expected payoff reaches
$-0.58$ at the intermediate optimum, where audit incidence is $0.30$. Under
perfect durability, current auditing disappears and expected payoff returns to
$-0.68$. The interior payoff maximum reflects the interaction between the option
value of unused capacity and the endogenous composition and frequency of claims,
not a change in audit intensity after a claim.

\begin{table}[htbp]
 \centering
 \caption{Example parameters, equilibrium strategies, and outcomes}\label{tab:numerical}
 % Generated by analysis/verify_model.py; do not edit manually.
\begin{tabular}{lrrrr}
\toprule
Durability & $s$ & $W(s)$ & False filing $x_1(s)$ & Audit incidence \\
\midrule
Complete expiration & 0 & -0.680 & 0.0625 & 0.200 \\
Interior optimum & 0.500 & -0.580 & 0.375 & 0.300 \\
Perfect durability & 1 & -0.680 & 1.000 & 0.000 \\
\bottomrule
\end{tabular}

 \begin{minipage}{0.86\textwidth}\smallskip\footnotesize
 Notes: Parameters are $\pi=.36$, $\kappa=.1$, $L=g=F=1$. At $s=.90$, equilibrium audit incidence is set-valued. For $s>.90$, no audit occurs. False filing is the low type's equilibrium filing probability $x_1(s)$.
 Period-1 audit incidence is $q_1(s)D_1(s)$, where $q_1(s)$ is the audit probability conditional on a high claim.
 \end{minipage}
\end{table}

\subsection{The full-commitment benchmark}\label{sec:full-commitment}

Let $V^C(s)$ be the supremum of the expected payoffs under committed policies
that can publicly discard a surviving token at zero cost before the second
claimant reports. For $0\leq s_1<s_2\leq1$, a policy at $s_2$ can replicate any
policy at $s_1$. After an unused token survives at $s_2$, an
independent public draw retains it with probability $s_1/s_2$ and discards it
otherwise. The effective survival rate is then $s_2(s_1/s_2)=s_1$. The policy
follows the original plan using this effective availability history. Because
survival and the draw are independent of types conditional on nonuse, and
discarding is costless, this produces the same distribution of reports and
audits and the same expected payoff. Thus $V^C(s_2)\geq V^C(s_1)$.

With full commitment and public disposal, a more durable authorization can implement any policy feasible at a lower survival rate. In the grant example, the shared team can withdraw access to an unused slot by reassigning it under the funding authority’s rule. In the baseline model, the auditor lacks a way to make that disposal commitment.

\subsection{Unequal period weights}

The equality of endpoint payoffs used in the proof of Proposition~\ref{thm:design} relies on equal period weights.
However, the qualitative conclusion that there is a unique globally optimal interior survival rate persists for an open interval of unequal period weights around the equal-weight benchmark.

Let period-2 payoff receive weight
$\beta>0$, leaving all other primitives unchanged. Terminal equilibrium actions
are unchanged because the weight multiplies both terminal audit costs and losses.
Writing
\[
 a_\beta(s)=\kappa+s\beta\frac{\Delta}{L},
\]
the mixed-region payoff and the no-audit payoff are, respectively,
\[
 W_{m,\beta}(s)=\beta V^{\mathrm{no}}+s\beta\Delta
 -\frac{L\pi a_\beta(s)}{1-a_\beta(s)},
 \qquad
 W_{p,\beta}(s)=(1+\beta)V^{\mathrm{no}}+s\beta\Delta.
\]
Let $W_\beta$ denote the resulting piecewise equilibrium payoff.
For $\beta>1-\kappa$, the mixed/pure boundary $(1-\kappa)/\beta$ is below one.
In the mixed region,
\begin{align*}
 W'_{m,\beta}(s)
  &=L\beta\frac{\Delta}{L}\left[1-\frac{\pi}{[1-a_\beta(s)]^2}\right],\\
 W''_{m,\beta}(s)
  &=-\frac{2L\pi(\beta\frac{\Delta}{L})^2}{[1-a_\beta(s)]^3}<0.
\end{align*}
Thus, whenever $\kappa<1-\sqrt{\pi}$, the unique mixed-region maximizer is
$s_\beta^*=s^*/\beta<(1-\kappa)/\beta$. Let
$G=W(s^*)-W(0)>0$ denote the gain in \eqref{eq:strictgain}. Direct substitution
gives
\[
 W_\beta(s_\beta^*)-W_\beta(0)=G,
 \qquad
 W_\beta(s_\beta^*)-W_\beta(1)=G+(1-\beta)\Delta.
\]
Since $W_{p,\beta}$ is strictly increasing, $s_\beta^*$ is therefore the unique
global maximizer for
\[
 \beta\in\left(1-\kappa,\;1+\frac{G}{\Delta}\right).
\]
This open interval contains the equal-weight benchmark $\beta=1$.

\section{Conclusion}\label{sec:conclusion}

Durability changes both the future usefulness of an unused audit authorization and
the credibility of current auditing. In the two-period one-token game, greater
durability raises the opportunity cost of auditing today. Within the mixed region,
equilibrium responds through more false claims rather than a change in the
conditional audit probability; above the boundary, period-one auditing disappears.
When audit costs are below the cutoff in Proposition~\ref{thm:design}, we get a strictly optimal intermediate survival rate that dominates both complete expiration and
perfect durability. The interior result persists for an open interval of unequal
period weights around the symmetric benchmark.
Under full policy commitment, public disposal lets a more durable authorization reproduce every less-durable policy, restoring weak monotonicity. This benchmark requires a credible promise to discard some authorizations that survive. Once a slot survives, the auditor has an incentive to keep it available for the second claim because it still has value. In the grant closeout example, the shared review team can reassign an unused slot under the funding authority’s rule. Once reassigned, the slot is unavailable to the local officer.

\paragraph{Economic interpretation.}
The model separates the institution that determines the durability of an authorization from the auditor who subsequently decides whether to use it. The former sets the durability rule before individual claims are observed, whereas the latter acts after receiving claim-specific information. This institutional separation matters because the operating auditor cannot commit ex ante to how a surviving authorization will be used.
If instead the auditor can commit to a complete policy and publicly dispose of a surviving token, perfect durability can reproduce every outcome attainable under a lower survival rate, as the argument in Section~\ref{sec:full-commitment} shows. In that benchmark, there is therefore no benefit to having a separate institution impose partial expiration.

However, in the absence of commitment, division of authority matters because the two decision makers face the audit
token at different moments. The rule setter evaluates its effect on both claimants
before either arrives. The auditor deciding after the first claim compares the
current expected loss with the value of preserving the token for the second
claimant. An expiry rule changes that continuation value without requiring the
auditor to carry out a plan that is no longer sequentially attractive after a claim
has been observed.

In the closeout example, expiry returns the unused slot to the shared service.
The objective is the payoff from verifying claims within the closing
programme. The interpretation is most direct when the final claims come from
different recipients, the programme cannot obtain another specialist check
during closeout, and each recipient can see whether the review remains
available at filing.

The posterior mechanism has a direct economic interpretation. A current audit uses
the only token and reduces the continuation value.
The resulting opportunity cost for using the token raises the fraud posterior required for current auditing.
Claimants supply that posterior by cheating more often.
The benefits of false claims and the potential punishment when caught determine how frequently an auditor
must audit \emph{after} a claim to keep a low type indifferent, but they do not enter
the posterior target or the gross-payoff durability optimum. This separation
between sanction-driven conditional auditing and durability-driven posterior
adjustment follows from the binary mixed-equilibrium structure.

The analysis also distinguishes physical enforcement capacity from discretion over
that capacity. A durable token is mechanically more useful because it can survive
until the second period. Yet durability simultaneously changes the operating
auditor's willingness to spend the token in the first period. The
full-commitment benchmark keeps the physical advantage and neutralizes the incentive effect through
public disposal. A chance of reassignment can improve the timing of enforcement by changing the officer’s incentive to save the slot for the second claim.

\section*{Statements and Declarations}
\paragraph{Funding.} Financial support was provided by the National Research, Development and Innovation Office (NRDI), grant STARTING-24 150299.
\paragraph{Competing interests.} The author has no relevant financial or non-financial interests to disclose.
\paragraph{Use of artificial intelligence.} OpenAI Codex (model GPT-5.6 Sol) was used as a research-support tool during the development and preparation of this manuscript.
Its use included assistance with identifying relevant literature, reviewing and stress-testing the author's mathematical arguments, developing code for the numerical example, and improving the clarity and consistency of the exposition.
The author personally consulted and verified all cited sources and independently checked every assumption, derivation, proof, formal statement, computational result, and claim.
All research and editorial decisions were made by the author, who assumes full responsibility for the originality, accuracy, and integrity of the manuscript.
\paragraph{Data availability.} The code used to generate the table and figure is included in the supplementary material. % TODO: replace by zenodo link after acceptance.

\bibliography{references}

\end{document}